\documentclass[%
reprint,
superscriptaddress,
amsmath,amssymb,
prc,
floatfix,]%
{revtex4-1}

\usepackage{CJK}
\usepackage{graphicx}
\usepackage{dcolumn}
\usepackage{bm}
\usepackage{enumerate}
\usepackage[bookmarks=true,colorlinks=true,linkcolor=blue,
           citecolor=blue,hypertex,breaklinks=true,urlcolor=blue]{hyperref}
\usepackage{booktabs}
\usepackage{array}
\usepackage{multirow}

\usepackage{xcolor,amsmath}

\begin{document}
	
\title{Nuclear charge radius predictions using anisotropic kernel ridge regression with odd-even effects}

\begin{CJK*}{GBK}{}

 \author{Huan-Yu Zhang}
 \affiliation{Mathematics and Physics Department,
              North China Electric Power University, Beijing 102206, China}

 \author{Rui Jing}
 \affiliation{Mathematics and Physics Department,
              North China Electric Power University, Beijing 102206, China}

 \author{Zhen-Hua Zhang}
 \email{zhzhang@ncepu.edu.cn}
 \affiliation{Mathematics and Physics Department,
              North China Electric Power University, Beijing 102206, China}
 \affiliation{Hebei Key Laboratory of Physics and Energy Technology,
              North China Electric Power University, Baoding 071000, China}

 \author{Xin-Hui Wu}
 \affiliation{Department of Physics, Fuzhou University, Fuzhou 350108, China}

\date{\today}
	
\begin{abstract}
An anisotropic kernel ridge regression approach incorporating odd-even effects (AKRRoe) is
developed and applied to the prediction of nuclear charge radii by learning the residuals of the
Weizs\"acker-Skyrme (WS) model WS$^\ast$ and the relativistic continuum Hartree-Bogoliubov (RCHB) theory.
The hyperparameters are optimized by leave-one-out cross-validation using
1014 experimental charge radii with $Z\ge8$.
Compared with the original KRR, the root-mean-square (rms) deviations are reduced
from 0.0155 to 0.0083~fm for WS$^\ast$ and from 0.0157 to 0.0079~fm for RCHB.
The dependence of the charge radius predictions on the adopted regularization strengths
$\lambda$ and $\lambda_{\mathrm{oe}}$ is investigated.
To compare the performance of different KRR methods in describing fine structures of charge radii,
we examine both the charge radii and the odd-even staggering in the Ca isotopes and the $N=94$ isotones.
We also assess the extrapolation capability of AKRRoe.
The results show that AKRRoe has a clear advantage over KRR and KRRoe in global accuracy and extrapolation performance,
making it a promising tool for nuclear charge radius prediction.
\end{abstract}
	
\maketitle
\end{CJK*}

\section{Introduction}\label{sec:introduction}
	
The nuclear charge radius is a fundamental property of atomic nuclei.
Its evolution along isotopic and isotonic chains reveals information on
shell structure~\cite{Angeli2015_JPG42-055108, Gorges2019_PRL122-192502},
deformation and shape transitions~\cite{Wood1992_PR215-101, Cejnar2010_RMP82-2155},
as well as pairing correlations~\cite{Geldhof2022_PRL128-152501}.
Charge radii also provide important constraints on nuclear density distributions and exotic structures,
such as skins and halos~\cite{Tanihata1985_PRL55-2676, Tanihata2013_PPNP68-215, Meng2015_JPG42-093101}.
With the development of laser spectroscopy, electron scattering, and muonic-atom measurements,
charge radii have now been measured for more than one thousand nuclei
experimentally~\cite{Angeli2013_ADNDT99-69, Campbell2016_PPNP86-127, Li2021_ADNDT140-101440}.
Recent measurements of exotic isotopes have revealed pronounced odd-even staggering (OES)
and abrupt changes across shell closures, providing stringent tests for
nuclear models~\cite{Goddard2013_PRL110-032503, Hammen2018_PRL121-102501, Ruiz2016_NatPhys12-594,
Miller2019_NatPhys15-432, Gorges2019_PRL122-192502, Groote2020_NatPhys16-620,
Goodacre2021_PRL126-032502, Reponen2021_NC12-4596, Koszorus2021_NatPhys17-439,
Malbrunot-Ettenauer2022_PRL128-022502, Geldhof2022_PRL128-152501,
Takacs2026_NC17-11159, Staiger_arXiv2511.20537}.

Various theoretical approaches have been developed to describe nuclear charge radii,
including phenomenological formulas~\cite{Bohr1969_Book, Zeng1957_APS13-357, Nerlo-Pomorska1993_ZPA344-359,
Duflo1994_NPA576-29, Zhang2002_EPJA13-285, Lei2009_CTP51-123, Wang2013_PRC88-011301, Bayram2013_APPB44-1791,
Sheng2015_EPJA51-40, Jiao2025_MPLA40-2450216},
macroscopic-microscopic models~\cite{Buchinger1994_PRC49-1402, Buchinger2001_PRC64-067303,
Buchinger2005_PRC72-057305, Iimura2007_PRC76-057302, Iimura2008_PRC78-067301},
nonrelativistic~\cite{Fayans2000_NPA676-49, Stoitsov2003_PRC68-054312, Goriely2009_PRL102-242501,
Goriely2010_PRC82-035804, Reinhard2017_PRC95-064328, Reinhard2021_PRC103-054310,
Naito2023_PRC107-054307, Inakura2024_PRC110-054315},
and relativistic mean-field models~\cite{Lalazissis1999_ADNDT71-1, Geng2005_PTP113-785, Zhao2010_PRC82-054319,
Xia2018_ADNDT121-122-1, Zhang2020_PRC102-024314, An2020_PRC102-024307, Perera2021_PRC104-064313,
Zhang2022_ADNDT144-101488, Zhang2023_PRC108-024310, Naito2023_PRC107-054307, Xie2024_PRC110-064319,
Xie2025_PRC112-L021303, Pan2025_PRC112-024316}.
These approaches can give overall satisfactory descriptions over the entire nuclear chart,
but their root-mean-square (rms) deviations remain somewhat large.
Furthermore, it is still challenging for any global model to reproduce local features,
such as odd-even staggering and kinks, across the entire nuclear chart.
Some models based on local relations can achieve quite small rms deviations,
even as low as about 0.004~fm~\cite{Piekarewicz2010_EPJA46-379, Sun2014_PRC90-054318,
Bao2016_PRC94-064315, Sun2017_PRC95-014307, Bao2020_PRC102-014306, Ma2021_PRC104-014303,
Li2023_ChinPhysC47-084104, Bao2023_NPR40-141}.
However, the extrapolation power of these models is rather weak.

Machine-learning methods have been widely applied to various problems in
nuclear physics~\cite{Bedaque2021_EPJA57-100, Gao2021_NST32-109, Boehnlein2022_RMP94-031003,
He2023_NST34-88, He2023_SciChinaPAM66-282001}.
For nuclear charge radii, artificial neural networks~\cite{Akkoyun2013_JPG40-055106, Wu2020_PRC102-054323,
Bayram2023_PS98-125310, Yang2023_PRC108-034315},
convolutional neural networks~\cite{Su2023_Symmetry15-1040, Cao2023_NST34-152, Wu_arXiv2609.12393},
Bayesian neural networks~\cite{Utama2016_JPG43-114002, Ma2020_PRC101-014304,
Dong2022_PRC105-014308, Dong2023_PLB838-137726, Zhang2024_PRC110-014316,
Li2025_PRC112-014312, Xian2025_PLB868-139662, Yuan2026_EPJA62-111},
the radial basis function approach~\cite{Li2023_NPR_40-31, Li2026_ChinPhyC50-054102, Li2026_PRC114-014333},
large language model based framework~\cite{Guo2026_CPL43-110101},
and kernel ridge regression (KRR)~\cite{Ma2022_CPC46-074105, Tang2024_NST35-19, Tang2024_NSR41-927}
have been employed to learn systematic deviations that are not fully captured by conventional nuclear models.
In addition, several studies have focused on predicting nuclear charge density distributions
using neural networks~\cite{Shang2022_NST33-153, Shang2024_PRC110-014308, Guo2025_PS100-125308, Wang2026_NST37-93},
from which charge radii can subsequently be extracted.
Among these approaches, KRR is particularly suitable for residual learning because it combines a
nonlinear kernel representation with an explicit ridge penalty that suppresses overfitting.
Applied to several phenomenological charge radius formulas, KRR reduced their rms deviations to
approximately 0.017~fm~\cite{Ma2022_CPC46-074105}.
The KRR method was subsequently extended with odd-even effects (KRRoe) by introducing an additional kernel component
that distinguishes the proton- and neutron-number parities between two nuclei,
further improving the global predictive accuracy,
neutron-rich extrapolation, and the description of OES~\cite{Tang2024_NST35-19}.
These studies demonstrate that the performance of residual learning depends not only on the regression algorithm,
but also on how the kernel encodes correlations between nuclei.

The KRR method has provided successful descriptions of various aspects of nuclear physics,
including nuclear mass~\cite{Wu2020_PRC101-051301, Wu2021_PLB819-136387, Guo2022_Symmetry14-1078,
Wu2022_PLB834-137394, Du2023_ChinPhysC47-074108, Guo2024_PRC110-064310,
Wu2024_PRC109-024310, Wu2024_PRC110-034322, Tian2025_PRC112-064306, Wu2026_PLB882-141082},
charge radius~\cite{Ma2022_CPC46-074105, Tang2024_NST35-19, Tang2024_NSR41-927},
nuclear energy density functionals~\cite{Wu2022_PRC105-L031303, Chen2024_IJMPE33-2450012, Wu2025_ComPhy8-316},
and neutron-capture reaction cross-sections~\cite{Huang2022_CTP74-095302}, etc.
Nevertheless, conventional KRR generally employs an isotropic Gaussian kernel,
so that the correlation between two nuclei depends only on their Euclidean distance in the ($N, Z$) plane.
Consequently, nuclei at the same distance are assigned identical weights regardless of their relative directions.
In most cases, this isotropic assumption is not well-founded.
Along isotopic or isotonic chains, residual correlations may persist over longer ranges
than along diagonal directions on the nuclear chart.
To incorporate such directional correlations, an anisotropic KRR (AKRR) approach was
developed for nuclear mass predictions, using a symmetric combination of
two two-dimensional Gaussian functions without introducing additional weight parameters or extra
training inputs~\cite{Wu2024_PRC110-034322}.
The resulting cross-shaped kernel enhances the couplings among isotopes and isotones
while suppressing diagonal contributions.
Compared with isotropic KRR, AKRR substantially reduces the rms deviations and improves
both interpolation and neutron-rich extrapolation of nuclear masses.
Note that machine learning methods with anisotropic kernels have recently been applied to
nuclear charge radius predictions in Refs.~\cite{Ma2026_arXiv2607.15064, Kar2026_arXiv2608.25624}.

Although the odd-even kernel and the anisotropic kernel have each been shown to improve residual learning,
it remains to be explored how their combination affects the reconstruction of charge radius residuals.
In the present work, an AKRR approach incorporating odd-even effects (AKRRoe) is developed and
applied to reconstruct the charge radius residuals of the
Weizs\"acker-Skyrme (WS) model WS$^\ast$~\cite{Li2021_ADNDT140-101440} and
the relativistic continuum Hartree-Bogoliubov (RCHB) theory~\cite{Xia2018_ADNDT121-122-1}.
Since these two reference models incorporate different physical ingredients
and exhibit distinct residual patterns, their comparison enables us to assess
whether the inferred anisotropy is a general feature of charge radius residuals
or is specific to a particular model.
We first examine the hyperparameter landscape and regularization dependence,
and then compare the global rms deviations obtained with KRR, KRRoe, and AKRRoe.
The performance on fine-structure observables is evaluated through the OES of the
Ca isotopes~\cite{Ruiz2016_NatPhys12-594, Miller2019_NatPhys15-432} and the
$N=94$ isotones~\cite{Takacs2026_NC17-11159, Staiger_arXiv2511.20537},
which probe the isotopic and isotonic directions, respectively.
Finally, the extrapolation capability of the AKRRoe approach is investigated.

The paper is organized as follows.
The theoretical framework is introduced in Sec.~\ref{sec:framework},
and the numerical details are given in Sec.~\ref{sec:numerics}.
The results and discussion are presented in Sec.~\ref{sec:results},
followed by a brief summary in Sec.~\ref{sec:summary}.
	
\section{Theoretical framework} \label{sec:framework}

The general KRR function can be expressed as
\begin{equation}\label{eq:krr-function}
S(\bm{x_j})=\sum_{i=1}^{m} K(\bm{x_i},\bm{x_j})\alpha_i \ ,
\end{equation}
where $\bm{x_i}$ denotes the location of a nucleus in the nuclear chart with $\bm{x}_i=(N_i, Z_i)$,
$m$ is the number of training samples, $\alpha_i$ are the regression weights,
and $K(\bm{x_i},\bm{x_j})$ is the kernel function that measures the similarity between two nuclei.

In conventional KRR, the similarity between two nuclei is described by an
isotropic Gaussian kernel
\begin{equation}\label{eq:krr-kernel}
K^{\rm iso}(\bm{x_i},\bm{x_j})=\mathrm{exp}\left(-\frac{||\bm{x_i}-\bm{x_j}||^2}{2\sigma^2}\right) \ ,
\end{equation}
where $||\bm{x_i}-\bm{x_j}||=\sqrt{(N_i-N_j)^2 + (Z_i-Z_j)^2}$ is the Euclidean distance between two nuclei,
and $\sigma$ is a hyperparameter that defines the length scale over
which the Gaussian kernel exerts influence on the nuclear chart.

Because $K^{\rm iso}(\bm{x_i},\bm{x_j})$ depends only on the Euclidean
distance $||\bm{x_i}-\bm{x_j}||$, nuclei at the same distance are assigned the same
kernel weight, irrespective of their relative direction in the $(N, Z)$ plane.
In general, the appropriate length scales are anisotropic across the nuclear chart,
with particularly strong correlations along isotopic and isotonic chains.
Therefore, the kernel function can be reformulated as a single
two-dimensional Gaussian kernel by introducing an anisotropic Gaussian kernel.
As demonstrated in Ref.~\cite{Wu2024_PRC110-034322}, enhancing the correlations
among isotopes and isotones can help to improve the nuclear mass predictions.
Considering the comparable impacts of the neutron and proton directions on the nuclear chart,
the isotropic Gaussian kernel is replaced by the following symmetric double-Gaussian kernel in AKRR
\begin{align}\label{eq:akrr-kernel}
K^{\rm aniso}(\bm{x_i},\bm{x_j}) =
 & \frac{1}{2} \left\{ \exp \left[
  -\frac{(N_i-N_j)^2}{2\sigma_1^2}
  -\frac{(Z_i-Z_j)^2}{2\sigma_2^2} \right] \right. \nonumber\\
 & \left. + \exp \left[ -\frac{(N_i-N_j)^2}{2\sigma_2^2} - \frac{(Z_i-Z_j)^2}{2\sigma_1^2}
   \right] \right\} \ .
\end{align}
This kernel function preserves the same length scale along the
neutron and proton directions, but allows different
length scales along tilted directions on the nuclear chart.
The factor \(1/2\) ensures that when $\sigma_1 = \sigma_2 = \sigma$,
Eq.~\eqref{eq:akrr-kernel} reduces exactly to the isotropic kernel in Eq.~\eqref{eq:krr-kernel}.
This anisotropic kernel function is invariant under the interchange of $\sigma_1$ and $\sigma_2$.
Throughout this work, the two widths are labeled according to $0<\sigma_1\le\sigma_2$,
so that $\sigma_1$ and $\sigma_2$ denote the short- and long-range components, respectively.
Parameters related by this interchange consequently define the same kernel matrix and yield identical predictions.
This convention provides a unique representation for each parameter set.
When $\sigma_2\gg\sigma_1$, one component is elongated along the neutron direction
and the other along the proton direction.
Their combination produces a cross-shaped distribution in the ($\Delta N, \Delta Z$) plane.
At a fixed Euclidean distance, AKRR therefore assigns larger kernel weights to nuclei
located along the same isotopic or isotonic chain than to nuclei separated in a diagonal direction.

To include odd-even effects, an additional kernel function $K_\mathrm{oe}(\bm{x_i},\bm{x_j})$
is introduced to enhance the correlations between nuclei with the same number-parity of neutron and proton,
which is written as
\begin{equation}\label{eq:oe-kernel}
K_\mathrm{oe}(\bm{x_i},\bm{x_j}) = \delta_\mathrm{oe}(\bm{x_i},\bm{x_j})
\mathrm{exp}\left(-\frac{||\bm{x_i}-\bm{x_j}||^2}{2\sigma_\mathrm{oe}^2}\right) \ .
\end{equation}
$\delta_\mathrm{oe}(\bm{x_i},\bm{x_j})=1$ (0) if two nuclei have
the same (different) number-parity of proton and neutron.
$\sigma_\mathrm{oe}$ is a hyperparameter defining the range that the kernel affects.
Note that the kernel function $K_\mathrm{oe}(\bm{x_i},\bm{x_j})$ can also be
written in an anisotropic form analogous to Eq.~\eqref{eq:akrr-kernel}.
Our calculations show that the results obtained with this anisotropic form are quite similar to
those obtained with the present isotropic form.
Therefore, the odd-even kernel function $K_\mathrm{oe}(\bm{x_i},\bm{x_j})$
is retained in the isotropic form, which involves fewer hyperparameters.

The full kernel used in the AKRRoe approach is
\begin{equation}\label{eq:akrroe-kernel}
\bm{K} = \bm{K}^{\rm aniso} +\frac{\lambda}{\lambda_{\mathrm{oe}}}\bm{K}_{\mathrm{oe}} \ ,
\end{equation}
where the hyperparameters $\lambda$ and $\lambda_{\mathrm{oe}}$
determine the regularization strength and are adopted to reduce the risk of overfitting.

The kernel weights $\alpha_i$ are determined by minimizing the following loss function
\begin{equation}\label{eq:loss}
\mathcal{L}(\bm{\alpha})=\sum_{i=1}^m\left[S(\bm{x_i})-y(\bm{x_i})\right]^2 +
 \lambda\bm{\alpha}^T\bm{K}\bm{\alpha} \ .
\end{equation}
The first term is the variance between the training data $y(\bm{x_i})$ and the AKRRoe prediction $S(\bm{x_i})$.
The second is the regularizer.
Minimizing the loss function Eq.~\eqref{eq:loss}, one obtains
\begin{eqnarray}
\bm{\alpha}=\left(\bm{K}+\lambda \bm{I}\right)^{-1}\bm{y} \ .
\end{eqnarray}
	
\section{Numerical details}\label{sec:numerics}

In the present work, a total of 1014 experimental charge radii with $Z \geq 8$ are considered,
which are taken from Refs.~\cite{Angeli2013_ADNDT99-69, Li2021_ADNDT140-101440}.
The AKRRoe function~\eqref{eq:krr-function} is trained to reconstruct the charge radius residuals,
i.e., the deviations $\Delta R(N, Z) = R^{\mathrm{exp}}(N, Z) - R^{\mathrm{th}}(N, Z)$
between the experimental values $R^{\mathrm{exp}}(N,Z)$ and the predictions $R^{\mathrm{th}}(N,Z)$
from the WS$^\ast$ model~\cite{Li2021_ADNDT140-101440} and the RCHB theory~\cite{Xia2018_ADNDT121-122-1}.

The hyperparameters and corresponding results for the KRR and KRRoe methods are taken from Ref.~\cite{Tang2024_NST35-19}.
Specifically, KRR employs two hyperparameters, $\sigma$ and $\lambda$,
whereas KRRoe employs four, namely $\sigma$, $\lambda$, $\sigma_{\mathrm{oe}}$, and $\lambda_{\mathrm{oe}}$;
the latter two enter an additional kernel function and account for odd-even effects~\cite{Wu2021_PLB819-136387}.
For AKRRoe, the five hyperparameters $\sigma_1$, $\sigma_2$, $\lambda$, $\sigma_{\mathrm{oe}}$,
and $\lambda_{\mathrm{oe}}$ are optimized by leave-one-out cross-validation.
For each hyperparameter set, the charge radius of each of the 1014 nuclei is predicted using
the AKRRoe method trained on the remaining 1013 nuclei.
The optimal hyperparameter set is selected by minimizing the
rms deviation between the experimental and predicted charge radii.
	
\section{Results and discussion}\label{sec:results}

\begin{table*}[!]
\caption{\label{tab:rms}
Hyperparameters of the KRR, KRRoe, and AKRRoe methods and the corresponding rms deviations
$\Delta_{\mathrm{rms}}^{(1014)}$ between the experimental charge radii and the predictions of the
WS$^\ast$ and RCHB models as well as their KRR-, KRRoe-, and AKRRoe-corrected results
for the 1014 experimental charge radii in Refs.~\cite{Angeli2013_ADNDT99-69, Li2021_ADNDT140-101440}.
The rms deviations $\Delta_{\mathrm{rms}}^{\rm new}$ are evaluated over 62 newly measured charge radii after
2021~\cite{Zhang2026_arXiv2608.18463}; the four Bi isotopes $^{187,188,189,191}$Bi that are predicted to be unbound
in the RCHB calculations are excluded for both the WS$^\ast$ and RCHB models to ensure a consistent comparison.
The hyperparameters and rms deviations for the KRR and KRRoe methods are taken from Ref.~\cite{Tang2024_NST35-19},
while those for the AKRRoe method are obtained in the present work.
}
\begin{tabular*}{0.8\textwidth}{@{\extracolsep{\fill}}lcccccclc}
\toprule[1pt]\specialrule{0em}{1pt}{1pt}
  Model & $\sigma$  & $\sigma_1$ & $\sigma_2$ & $\lambda$  & $\sigma_{\mathrm{oe}}$  & $\lambda_{\mathrm{oe}}$
        & $\Delta_{\mathrm{rms}}^{(1014)}$ (fm) & $\Delta_{\mathrm{rms}}^{\rm new}$ (fm) \\
  \hline
  WS$^\ast$        & --   & --   & --    & --   & --   & --   & 0.0210~\cite{Li2021_ADNDT140-101440} & 0.0203 \\
  WS$^\ast$+KRR    & 0.70 & --   & --    & 0.01 & --   & --   & 0.0155~\cite{Tang2024_NST35-19}      & 0.0185 \\
  WS$^\ast$+KRRoe  & 1.54 & --   & --    & 0.02 & 2.46 & 0.03 & 0.0096~\cite{Tang2024_NST35-19}      & 0.0194 \\
  WS$^\ast$+AKRRoe & --   & 0.62 & 7.46  & 0.03 & 1.16 & 0.42 & 0.0083                               & 0.0155 \\
  \hline
  RCHB             & --   & --   & --    & --   & --   & --   & 0.0350~\cite{Xia2018_ADNDT121-122-1} & 0.0281 \\
  RCHB+KRR         & 2.68 & --   & --    & 0.02 & --   & --   & 0.0157~\cite{Tang2024_NST35-19}      & 0.0162 \\
  RCHB+KRRoe       & 1.83 & --   & --    & 0.01 & 2.73 & 0.02 & 0.0092~\cite{Tang2024_NST35-19}      & 0.0182 \\
  RCHB+AKRRoe      & --   & 0.88 & 6.11  & 0.01 & 1.31 & 0.24 & 0.0079                               & 0.0169 \\
\bottomrule[1pt]
\end{tabular*}
\end{table*}

Table~\ref{tab:rms} shows the optimal hyperparameters and the resulting rms deviations for the KRR, KRRoe,
and AKRRoe corrections applied to the WS$^\ast$ and RCHB models.
For both the WS$^\ast$+AKRRoe and RCHB+AKRRoe models, the short-range component $\sigma_1$
is significantly smaller than the long-range component $\sigma_2$.
This large disparity indicates that the residual correlations are elongated along specific directions,
effectively enhancing the similarity among nuclei
in the same isotopic or isotonic chain while suppressing diagonal couplings.
For the 1014 nuclei, the conventional KRR already brings substantial improvements and reduces the
rms deviations to about 0.015~fm for both the WS$^\ast$ model and the RCHB theory.
After incorporating the odd-even effects, KRRoe further lowers the rms deviations to about 0.009~fm,
corresponding to a reduction of approximately 40\% relative to KRR.
After adopting the anisotropic double-Gaussian kernel, AKRRoe achieves the smallest global rms deviations,
namely 0.0083~fm for WS$^\ast$ and 0.0079~fm for RCHB, which corresponds to a further reduction of
approximately 14\% compared with KRRoe.

The predictive performance on the newly measured charge radii after 2021~\cite{Zhang2026_arXiv2608.18463}
provides a more stringent test of generalization ability.
Although 66 new charge radii are available, four Bi ($Z=83$) isotopes $^{187,188,189,191}$Bi
are unbound in the RCHB calculations.
To ensure a consistent comparison, these four nuclei are excluded for both the WS$^\ast$ and RCHB models,
so that the rms deviations $\Delta_{\mathrm{rms}}^{\rm new}$ are evaluated over the remaining 62 nuclei.
Table~\ref{tab:rms} shows that, for the WS$^\ast$ model, the KRR and KRRoe corrections
only modestly reduce the rms deviation on the newly measured charge radii,
from 0.0203~fm to 0.0185 and 0.0194~fm for KRR and KRRoe, respectively,
indicating a limited improvement.
This can be attributed to the high intrinsic accuracy of the WS$^\ast$ model,
which yields an rms deviation of 0.0210~fm over the 1014 nuclei,
thereby limiting the scope for KRR and KRRoe to capture additional residual structures.
These results also indicate that an isotropic kernel, which depends only on the Euclidean distance
in the $(N,Z)$ plane, is insufficient to convey residual information.
In contrast, the AKRRoe correction reduces this deviation to 0.0155~fm, representing a clear enhancement.
This indicates that AKRRoe can capture residual structures even when the reference model already has a low rms deviation.
For the RCHB theory, which has a larger initial rms deviation of 0.0281~fm on the new data,
all three corrections improve the description over the uncorrected value.
KRR and AKRRoe yield comparable results (0.0162 and 0.0169~fm, respectively),
both outperforming KRRoe (0.0182~fm).
These results indicate that the benefit of residual learning for newly measured nuclei depends on both
the reference model and the kernel: the RCHB theory, which has larger initial deviations, exhibits a larger
relative improvement, whereas the lowest rms deviation on the new data is achieved by WS$^\ast$+AKRRoe.

\begin{figure}[!]
\centering
\includegraphics[width=1.0\linewidth]{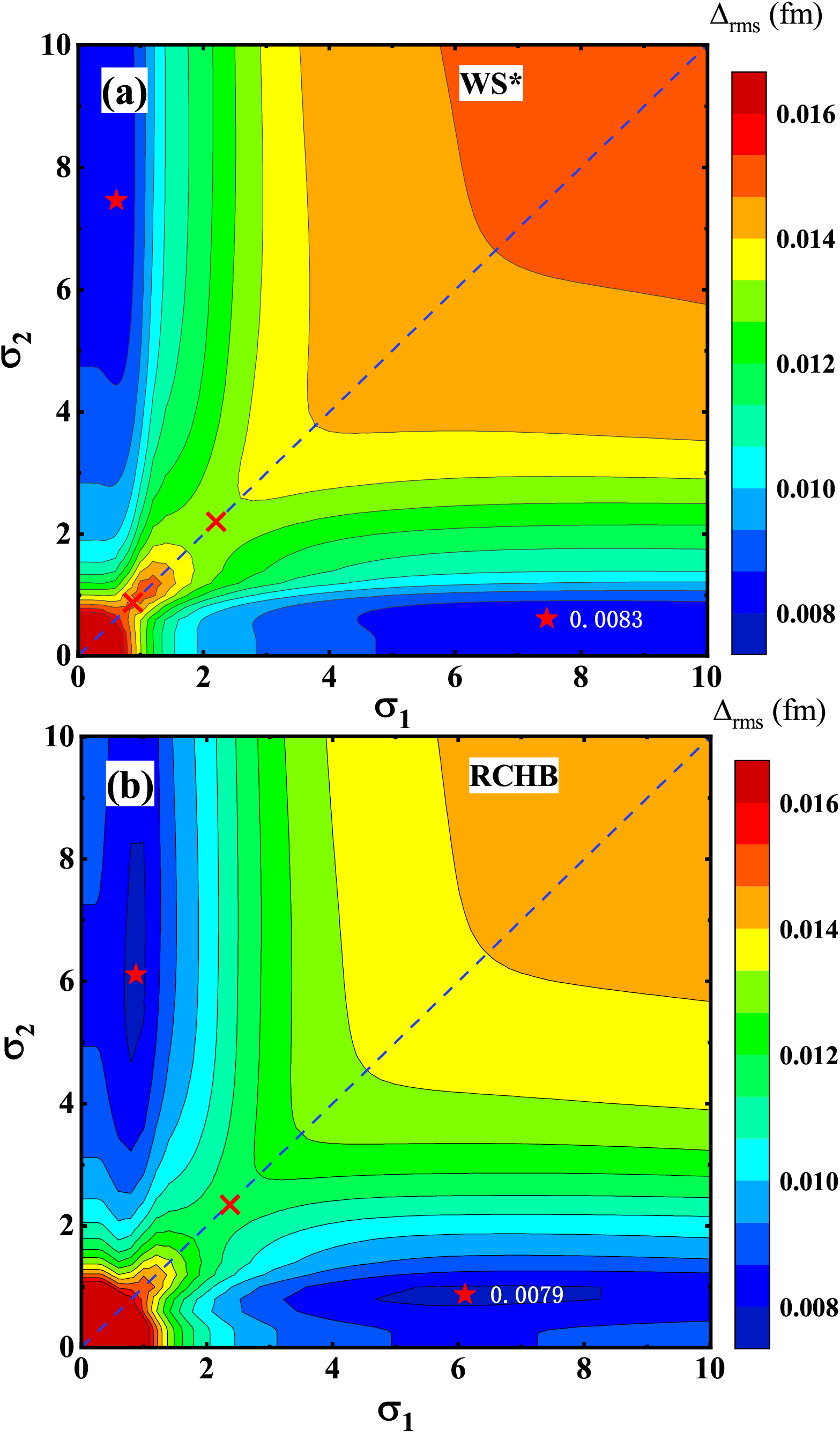}
\caption{\label{fig:sig}
The rms deviations obtained by leave-one-out cross-validation are shown as functions of the two
AKRRoe kernel widths $\sigma_1$ and $\sigma_2$ for (a) the WS$^\ast$ model and (b) the RCHB theory.
The red stars mark the global minima.
The blue dashed lines denote $\sigma_1=\sigma_2$, along which AKRRoe reduces to conventional KRRoe.
The red crosses denote the local minima on the $\sigma_1=\sigma_2$ line.
The remaining hyperparameters $\lambda$, $\sigma_{\mathrm{oe}}$ and $\lambda_{\mathrm{oe}}$ are fixed at
their optimal values listed in Table~\ref{tab:rms}.
}
\end{figure}

The rms deviations obtained with AKRRoe in the leave-one-out cross-validation for different
hyperparameters $(\sigma_1,\sigma_2)$ are shown in Fig.~\ref{fig:sig}.
The remaining hyperparameters $\lambda$, $\sigma_{\mathrm{oe}}$, and $\lambda_{\mathrm{oe}}$ are fixed at
their optimal values listed in Table~\ref{tab:rms}.
Because the double-Gaussian kernel is invariant under the interchange of $\sigma_1$ and $\sigma_2$,
both $\Delta_{\mathrm{rms}}$ surfaces are symmetric about the dashed line $\sigma_1=\sigma_2$.
Along this line, the two Gaussian components coincide, and AKRRoe reduces exactly to the conventional isotropic KRRoe.
Note that the optimal hyperparameters $\sigma_{\mathrm{oe}}$ and $\lambda_{\mathrm{oe}}$ in KRRoe
differ from those in AKRRoe; therefore, the values on the dashed line do not serve as a direct reference
for assessing the improvement brought by the anisotropic kernel geometry.

For the WS$^\ast$ model, as shown in Fig.~\ref{fig:sig}(a),
the isotropic cases form a ridge on the two-dimensional $\Delta_{\mathrm{rms}}$ surface.
The two local KRRoe minima at $\sigma_1=\sigma_2$ become saddle points
when the two widths are allowed to vary independently.
Moving away from the isotropic line leads to a pronounced decrease in the rms deviation.
The two global minima are located at $(\sigma_1,\sigma_2) = (0.62, 7.46)$ and $(7.46, 0.62)$.
Following the convention $\sigma_1 \leq \sigma_2$, the optimized AKRRoe widths are written as $(0.62, 7.46)$.
The corresponding rms deviation is 0.0083~fm, compared with 0.0155~fm for KRR and 0.0096~fm for KRRoe.
A qualitatively similar topology is obtained for RCHB, as shown in Fig.~\ref{fig:sig}(b).
After relaxing the isotropic constraint, the two global minima are located at
$(\sigma_1,\sigma_2) = (0.88, 6.11)$ and $(6.11, 0.88)$.
The optimized AKRRoe widths are therefore $(\sigma_1,\sigma_2) = (0.88, 6.11)$.
The rms deviation is reduced to 0.0079~fm, compared with 0.0157~fm for KRR and 0.0092~fm for KRRoe.
It can also be seen that both $\Delta_{\mathrm{rms}}$ surfaces are quite soft around the minima,
especially for the WS$^\ast$ model.
Large changes in the Gaussian widths result in only minor variations in $\Delta_{\mathrm{rms}}$.
This feature will be discussed later.

\begin{figure}[!]
\centering
\includegraphics[width=1.0\linewidth]{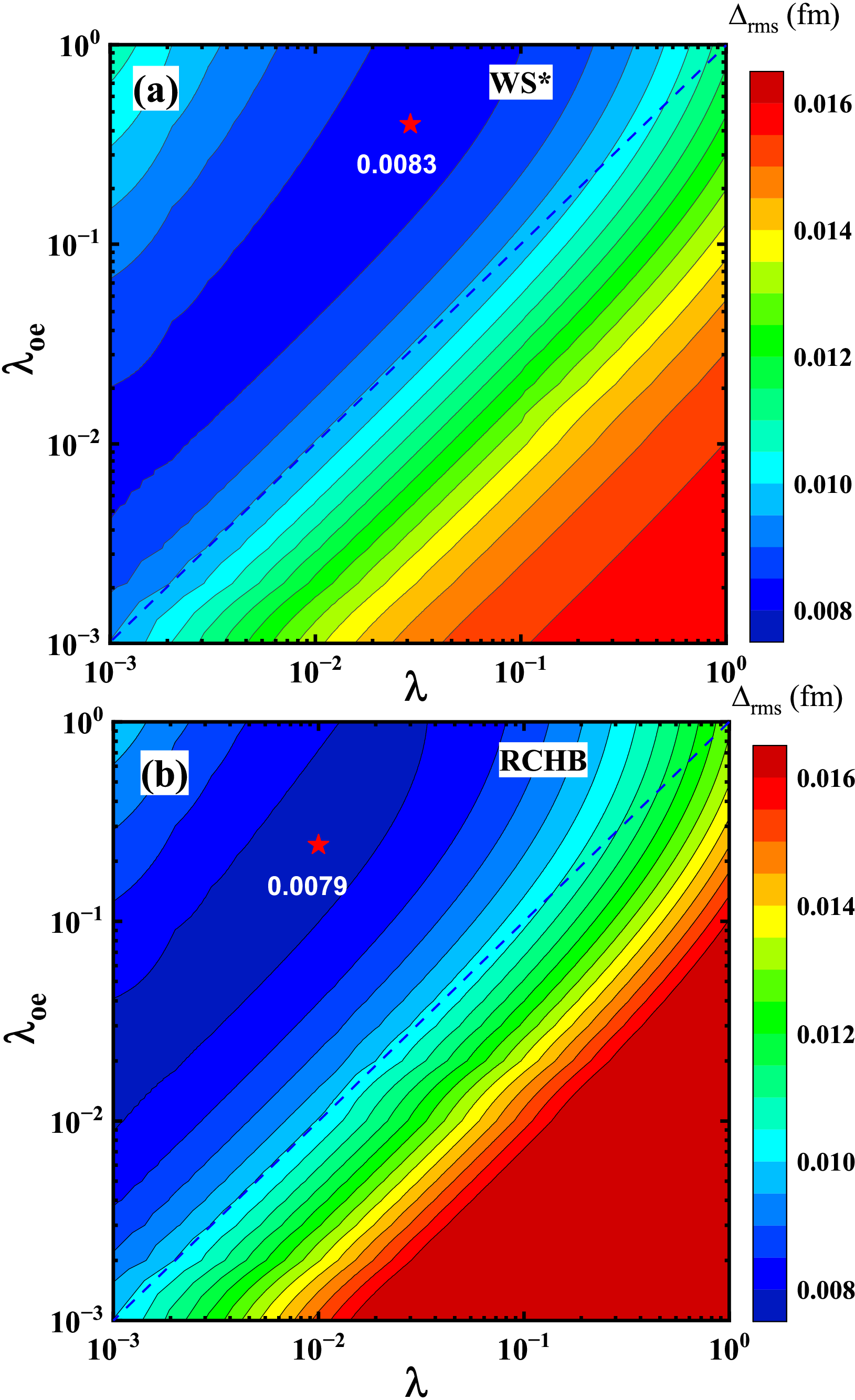}
\caption{\label{fig:lam}
Same as Fig.~\ref{fig:sig}, but showing the rms deviations obtained with different values of
$\lambda$ and $\lambda_{\mathrm{oe}}$.
The blue dashed lines denote $\lambda=\lambda_{\mathrm{oe}}$.
The remaining hyperparameters $\sigma_1$, $\sigma_2$, and $\sigma_{\mathrm{oe}}$ are fixed at
their optimal values listed in Table~\ref{tab:rms}.
}
\end{figure}

To investigate whether the results depend on the adopted regularization strengths
$\lambda$ and $\lambda_{\mathrm{oe}}$ in charge radius predictions,
we performed leave-one-out cross-validation with the Gaussian widths $\sigma_1$, $\sigma_2$,
and $\sigma_{\mathrm{oe}}$ fixed at their optimal values.
Figs.~\ref{fig:lam}(a) and (b) show the rms deviations obtained with different values
of $\lambda$ and $\lambda_{\mathrm{oe}}$ for the WS$^\ast$ model and the RCHB theory, respectively.
The results for the two models are quite similar.
The optimal combinations of $\lambda$ and $\lambda_{\mathrm{oe}}$ show an approximately linear relation,
especially when their values are small.
Note that $\lambda/\lambda_{\mathrm{oe}}$ is precisely the coefficient before $K_\mathrm{oe}$
in Eq.~\eqref{eq:akrroe-kernel}; therefore, similar values of $\lambda/\lambda_{\mathrm{oe}}$
correspond to similar weights of the odd-even kernel and yield similar rms deviations in AKRRoe.
It can also be seen that even when $\lambda/\lambda_{\mathrm{oe}}$ is varied around the minima,
the $\Delta_{\mathrm{rms}}$ surfaces remain rather soft.
This indicates that the substantial reduction in the rms deviation arises primarily
from the structure of the kernel rather than from fine-tuning of the regularization strengths.

To assess the performance of different KRR methods in describing fine structures
of the nuclear charge radius, we examine both the charge radii and the OES in
the Ca isotopes ($Z=20$) and the $N=94$ isotones.
These two cases allow us to probe residual correlations along the neutron and proton
directions of the nuclear chart, respectively.
The OES can be quantified by the following three-point indicator
\begin{align}\label{eq:oes}
\Delta_r^{(3)}(q)=\frac{1}{2}
\left[ r_{\rm c}(q-1)-2r_{\rm c}(q)+r_{\rm c}(q+1) \right] \ ,
\end{align}
where $q=N (Z)$ for an isotopic (isotonic) chain with fixed $Z$ ($N$),
and $r_{\rm c}$ is the rms charge radius.

The Ca isotopic chain is selected because the evolution of charge radii in calcium isotopes
has attracted considerable interest~\cite{Ruiz2016_NatPhys12-594, Miller2019_NatPhys15-432}.
Notably, the charge radii of $^{48}$Ca and $^{40}$Ca are quite close to each other,
giving rise to an inverted parabolic trend in this region.
Moreover, pronounced OES is observed for $N<28$, reflecting the fine structure of the charge radii along the chain.
These features together provide stringent tests for nuclear models.
The $N=94$ isotonic chain is chosen not merely as a representative example of isotonic evolution.
Recent high-precision measurements of the Lu-Yb charge-radius difference have revived interest
in the pronounced isotonic OES in the deformed rare-earth region~\cite{Takacs2026_NC17-11159}.
In particular, the updated Lu measurement disfavors the previously
reported inversion of the Yb-Lu-Hf staggering pattern.
Moreover, Ref.~\cite{Takacs2026_NC17-11159} reported that the corresponding OES indicators
are substantially larger than those found in the other spherical and deformed chains considered in that work.
At the same time, the Skyrme and Fayans density functional calculations employed in that study reproduce
mainly the smooth evolution of charge radii and predict only weak OES along the $N=94$ isotonic chain.
Consequently, the $N=94$ isotones serve as a particularly demanding benchmark for methods aimed at
reconstructing local charge-radius correlations.

\begin{figure*}[h]
\centering
\includegraphics[width=0.8\linewidth]{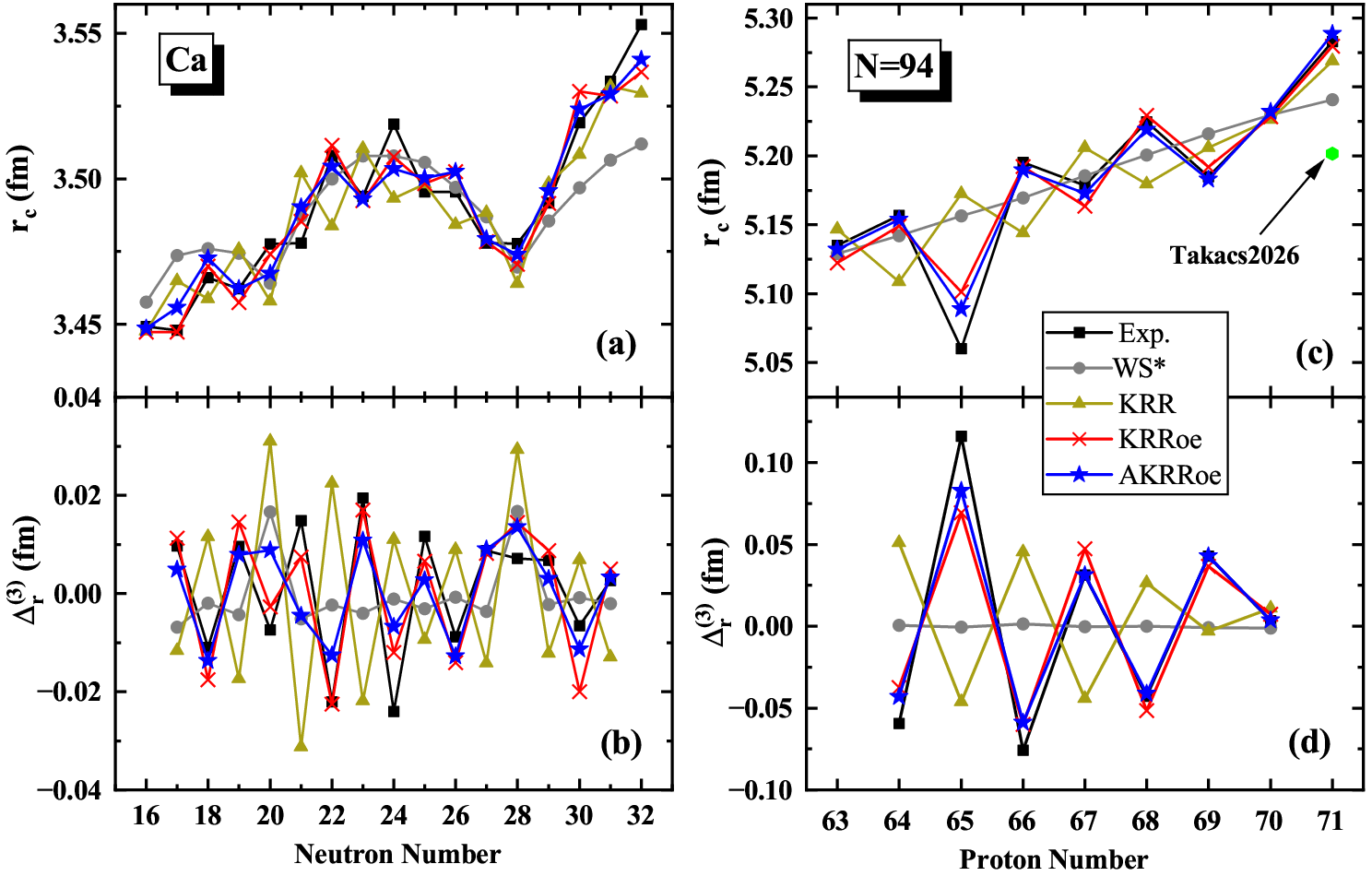}
\caption{\label{fig:oes1}
Experimental and calculated charge radii together with the OES parameter $\Delta_r^{(3)}$
for the Ca isotopes (left panel) and the $N=94$ isotones (right panel).
The KRR, KRRoe, and AKRRoe results are obtained as residual corrections to the WS$^\ast$ model.
The green hexagon denotes the experimental charge radius of $^{165}$Lu taken from Ref.~\cite{Takacs2026_NC17-11159}.
}
\end{figure*}

\begin{figure*}[h]
\centering
\includegraphics[width=0.8\linewidth]{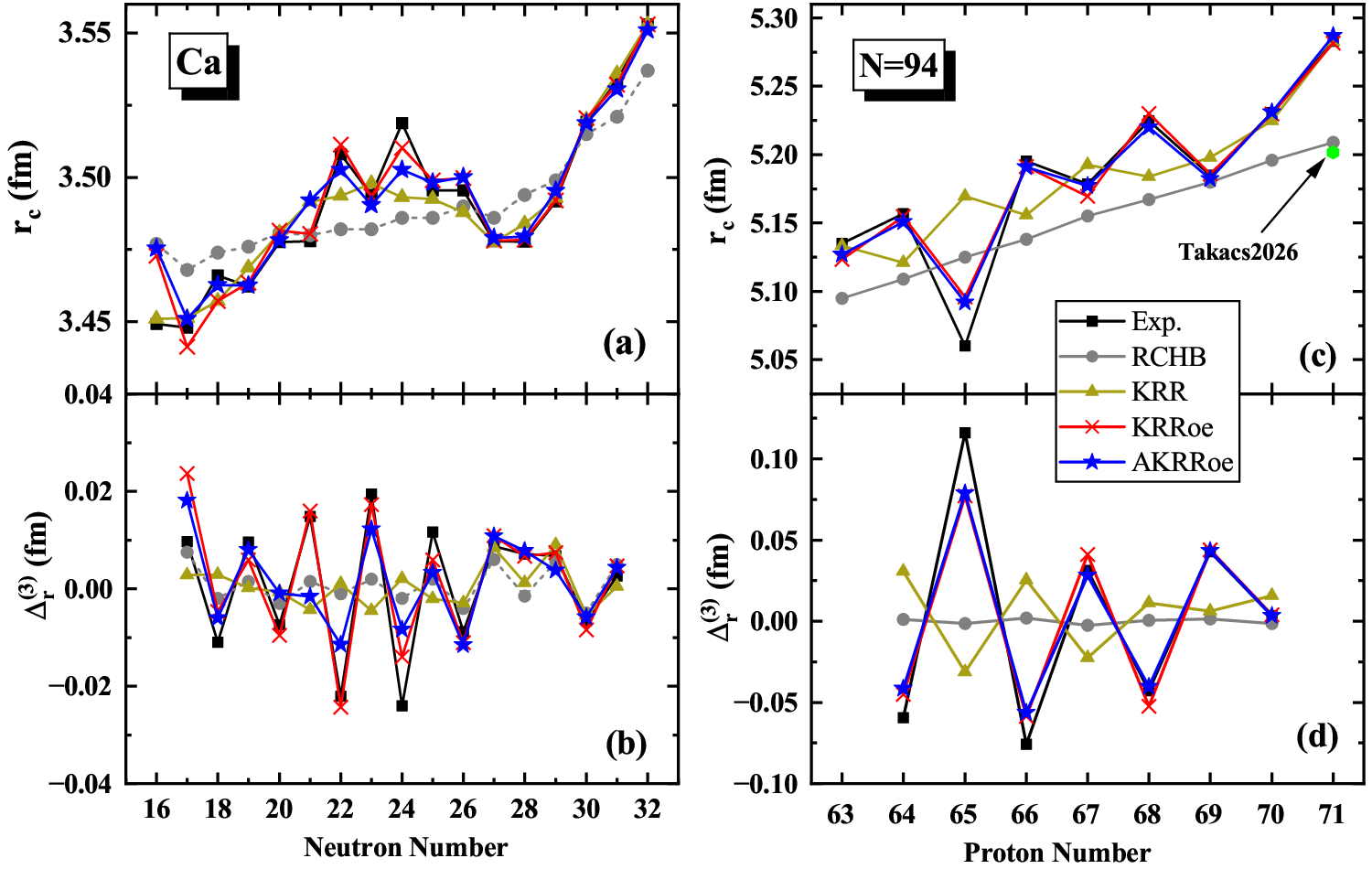}
\caption{\label{fig:oes2}
Same as Fig.~\ref{fig:oes1}, but for the results obtained with the RCHB theory.
}
\end{figure*}

The experimental and calculated charge radii together with the OES parameter
$\Delta_r^{(3)}$ for the Ca isotopes and the $N=94$ isotones are shown
in the left and right panels of Figs.~\ref{fig:oes1} (for WS$^\ast$)
and \ref{fig:oes2} (for RCHB), respectively.
The $^{165}$Lu charge radius reported in Ref.~\cite{Takacs2026_NC17-11159}
is substantially smaller than the previous value,
indicating that the OES persists with further increasing proton number in this isotonic chain.
As shown in Figs.~\ref{fig:oes1}(a) and (b), the WS$^\ast$ calculation describes primarily
the smooth trend of the charge radii and yields little OES.
After applying the KRR correction, the description of the charge radii is improved and the OES emerges.
However, the phase of the calculated OES remains opposite to the experimental data.
Thus, although KRR significantly improves the overall description of charge radii,
it still struggles to reproduce the observed OES.
By incorporating odd-even effects, KRRoe reproduces the OES rather well.
AKRRoe also yields a stable alternating pattern and corrects the overall phase relative to conventional KRR,
but its OES amplitude is smaller than both the experimental data and that obtained with KRRoe.
This is because the optimal $\sigma_{\mathrm{oe}}$ in AKRRoe is about half of that in KRRoe (see Table~\ref{tab:rms}).
The anisotropic kernel $K^{\rm aniso}$ has a cross-shaped form that enhances correlations among nuclei
sharing the same neutron or proton number while suppressing the influence of diagonal neighbors.
Consequently, residual information propagates more coherently along isotopic and isotonic chains,
including the correlations associated with the OES, thereby producing effects similar to those
of the odd-even kernel function $K_\mathrm{oe}$.
Therefore, a competition exists between these two types of kernels.
We find that a larger $\sigma_{\mathrm{oe}}$ can provide a good description of the OES,
but at the expense of the extrapolation ability.
The global minima in AKRRoe balance the effects of these two types of kernels,
providing a good description of both the nuclear charge radii and the OES,
together with reliable extrapolation of the charge radii.

For the $N=94$ isotones, as shown in Figs.~\ref{fig:oes1}(c) and (d),
the WS$^\ast$ calculations give only a monotonically increasing trend in charge radii,
with $\Delta_r^{(3)}$ remaining close to zero for all isotones.
This behavior is quite similar to that of the density functional calculations
reported in Ref.~\cite{Takacs2026_NC17-11159}.
After applying the KRR correction, the staggering appears,
but the phase of the calculated OES again remains opposite to the experimental data.
The results of AKRRoe are quite similar to those obtained with KRRoe in reproducing the observed OES,
but are slightly better at $Z=64$, $65$.
This indicates that the isotonic correlations are well captured by the anisotropic kernel.

As shown in Figs.~\ref{fig:oes2}(a) and (b), the RCHB calculations are less accurate
than the WS$^\ast$ model owing to the spherical assumption.
In particular, the inverted parabolic trend in the Ca isotopes is not reproduced,
and the calculated charge radii for the $N=94$ isotones are notably underestimated.
Similar to the WS$^\ast$ model, the pronounced OES in the Ca isotopes and $N=94$
isotones is also not reproduced by the RCHB theory.
It is further seen that after applying the KRR, KRRoe, or AKRRoe corrections,
the results become quite similar to those obtained with the WS$^\ast$ model.

\begin{figure*}[!]
\centering
\includegraphics[width=0.8\linewidth]{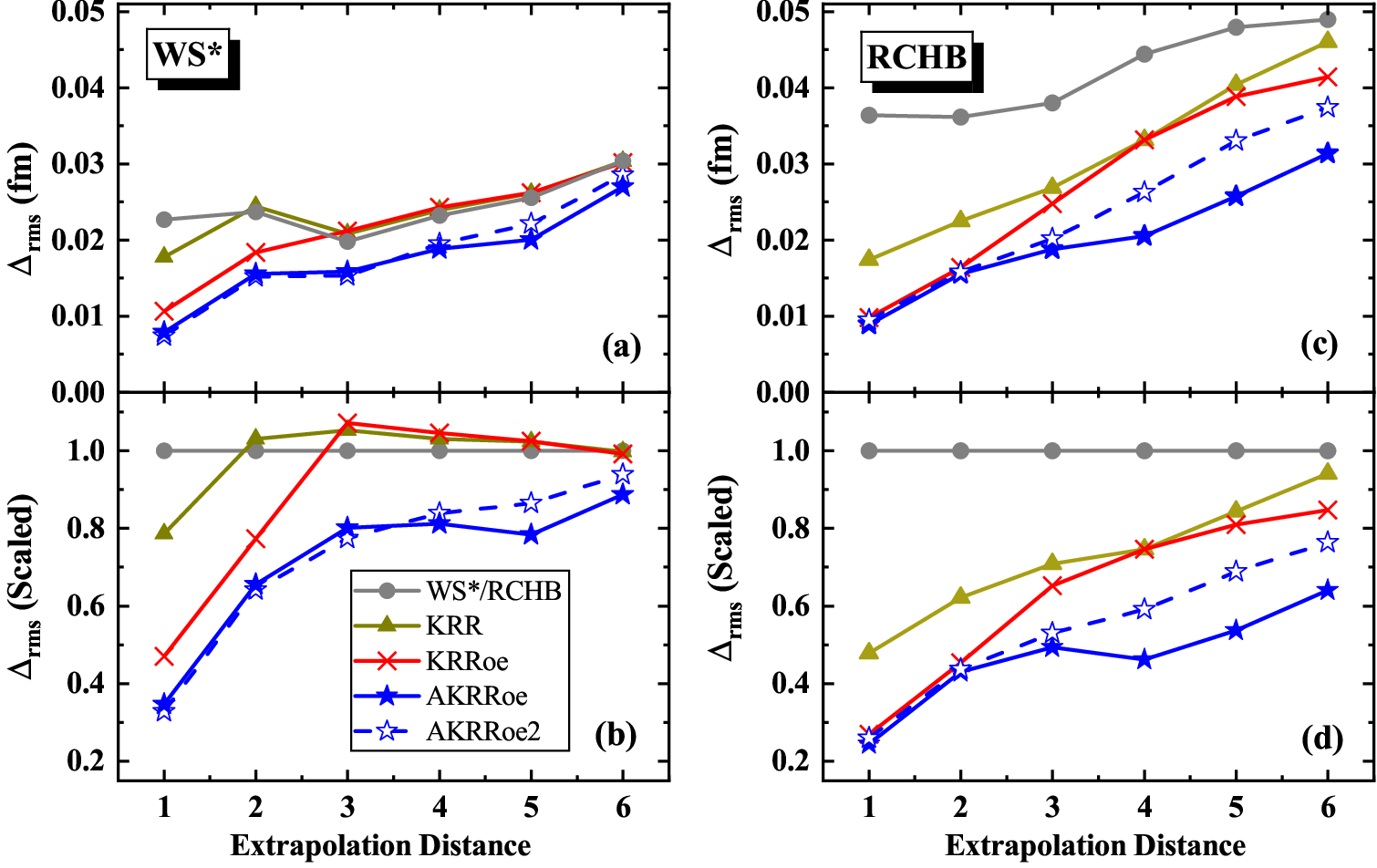}
\caption{\label{fig:extra}
Comparison of the extrapolation ability of the
KRR, KRRoe and AKRRoe for the neutron-rich region by considering
six test sets with different extrapolation distances.
The upper panels show the absolute rms deviations,
while the lower panels show the deviations scaled to the corresponding
rms deviations for these two models without KRR, KRRoe and AKRRoe corrections.
For AKRRoe2, the results are obtained using $\sigma_2=5.00$ for WS$^\ast$ and
$\sigma_2=4.00$ for RCHB, while the remaining hyperparameters are kept the same as in AKRRoe.
}
\end{figure*}

To examine the extrapolation performance towards the neutron-rich region,
we adopt the data partition scheme from Ref.~\cite{Tang2024_NST35-19}.
For each isotopic chain with more than nine measured nuclei, the six most neutron-rich nuclei
are excluded from the training set.
These removed nuclei are then divided into six test sets according to their distance
from the neutron-rich boundary of the training region.
Each test set comprises 47 nuclei, and the common training set consists of the remaining 732 nuclei.
Test set 1 corresponds to the shortest extrapolation distance,
while test set 6 represents the farthest extrapolation considered in this work.
The same partition is applied to both the WS$^\ast$ model and RCHB theory.
All hyperparameters are fixed to the values obtained from the previous leave-one-out cross-validation.

The extrapolation results based on the WS$^\ast$ model are presented in Figs.~\ref{fig:extra}(a) and (b).
The upper panels display the absolute rms deviations,
while the lower panels show the deviations normalized by the corresponding rms deviations
obtained without any KRR, KRRoe, or AKRRoe correction.
It can be seen that KRR improves the WS$^\ast$ result for the first test set,
but becomes comparable to or slightly worse than the WS$^\ast$ model for
several larger extrapolation distances.
KRRoe yields a substantial reduction for the first two test sets,
although its advantage diminishes rapidly as the extrapolation distance increases.
In contrast, AKRRoe remains more accurate than the WS$^\ast$ reference for all six test sets.
To investigate the sensitivity of the extrapolation to the long-range component of the anisotropic kernel,
we perform an additional AKRRoe calculation with $\sigma_2 = 5.00$,
while keeping the other hyperparameters unchanged.
The results are denoted as AKRRoe2 in Fig.~\ref{fig:extra}(a).
For AKRRoe2, the global rms deviation is 0.0085~fm, which is only slightly larger than the
value of 0.0083~fm obtained with the original AKRRoe ($\sigma_2 = 7.46$).
The extrapolation rms deviations of AKRRoe2 remain close to those of AKRRoe for the first four test sets,
with a marginal improvement for the first three test sets,
while they become slightly larger for the last two test sets.

The corresponding results based on the RCHB theory are presented in Figs.~\ref{fig:extra}(c) and (d).
Similarly, an additional AKRRoe2 calculation is performed with $\sigma_2 = 4.00$,
while keeping the other hyperparameters unchanged.
For AKRRoe2, the global rms deviation is 0.0082~fm, which is also slightly larger than the
value of 0.0079~fm obtained with the original AKRRoe ($\sigma_2 = 6.11$).
All these machine-learning corrections reduce the rms deviations of RCHB for the six test sets.
The improvements obtained with KRR and KRRoe gradually decrease with increasing extrapolation distance,
whereas AKRRoe gives the smallest rms deviation at each extrapolation step.
Even for test set 6, the rms deviation of AKRRoe is approximately 60\% of the corresponding RCHB value.
The larger relative improvement over RCHB arises from the larger and more systematic residuals
of the RCHB calculations, which provide a more distinct correlated component for the machine-learning correction.
In contrast to the WS$^\ast$ model, the extrapolation results for AKRRoe2 with RCHB
are quite similar to those for AKRRoe at short extrapolation distances,
but become considerably worse once the extrapolation distance exceeds that of test set 3.

This comparison demonstrates that, for both the WS$^\ast$ model and the RCHB theory,
the kernel width that minimizes the global rms deviation also provides robust extrapolation.
For the WS$^\ast$ model, reducing $\sigma_2$ from 7.46 to 5.00 slightly increases the global rms deviation
from 0.0083 to 0.0085~fm and yields larger extrapolation rms deviations for the last two test sets,
while the two choices give comparable results for the remaining four test sets.
A smaller $\sigma_2$ shortens the range over which the learned residual corrections
are transmitted along the isotopic and isotonic directions, which becomes disadvantageous
at larger extrapolation distances.
The larger $\sigma_2$ that minimizes the global rms deviation does not degrade extrapolation:
its extended correlation range does not propagate local residual fluctuations too far beyond
the boundary of the training region.
Thus, the globally optimized larger $\sigma_2$ provides a better balance between the range and
locality of the residual corrections in the neutron-rich region.
For the RCHB theory, the kernel width that minimizes the global rms deviation likewise yields good extrapolation performance:
reducing $\sigma_2$ from 6.11 to 4.00 gives similar results at short extrapolation distances,
but becomes considerably worse when the extrapolation distance exceeds that of test set 3.
This indicates that the RCHB theory is more sensitive to the choice of $\sigma_2$ at large extrapolation distances,
and that the globally optimized $\sigma_2$ is important for reliable extrapolation.
These results suggest that global rms minimization can serve as a practical criterion for selecting
the kernel width for extrapolation in nuclear charge radius predictions.

\section{Summary} \label{sec:summary}

We have developed an anisotropic kernel ridge regression approach with odd-even effects (AKRRoe) and applied it
to nuclear charge radius predictions by learning the residuals of the WS$^\ast$ and RCHB models.
The AKRRoe kernel combines two anisotropic Gaussian components to produce a
cross-shaped distribution that enhances residual correlations along isotopic and isotonic chains,
together with an odd-even kernel to account for the odd-even effects.
The five hyperparameters in AKRRoe are optimized by leave-one-out cross-validation using
1014 experimental charge radii with $Z\ge8$.
AKRRoe reduces the global rms deviation to 0.0083~fm for the WS$^\ast$ model
and 0.0079~fm for the RCHB theory.

The dependence on the adopted regularization strengths $\lambda$ and $\lambda_{\mathrm{oe}}$
in charge radius predictions is investigated.
It is found that for similar values of $\lambda/\lambda_{\mathrm{oe}}$,
AKRRoe provides similar rms deviations.
Even when the values of $\lambda/\lambda_{\mathrm{oe}}$ are changed around the minima,
the $\Delta_{\mathrm{rms}}$ surfaces remain rather soft.
To compare the performance of different KRR methods in describing fine structures of charge radii,
we examine both the charge radii and the OES in the Ca isotopes and the $N=94$ isotones.
AKRRoe is found to describe the OES well.
We also assess the extrapolation capability of AKRRoe.
The results show that AKRRoe has a clear advantage over KRR and KRRoe in both accuracy and extrapolation,
making it a promising tool for charge radius predictions.
These results indicate that an isotropic kernel, which depends only on the
Euclidean distance in the $(N,Z)$ plane, is insufficient for transmitting residual information.
In contrast, AKRRoe effectively captures residual correlations along both
neutron and proton directions through its cross-shaped kernel, which enhances correlations among nuclei
sharing the same neutron or proton number while suppressing the influence of diagonal neighbors.
Because the $\Delta_{\mathrm{rms}}$ landscape is relatively soft,
we also examine the sensitivity of the extrapolation to the long-range component of the anisotropic kernel.
This comparison indicates that, for both the WS$^\ast$ model and the RCHB theory,
the kernel width that minimizes the global rms deviation also provides robust extrapolation and serves as
a practical criterion for selecting the kernel width for extrapolation in nuclear charge radius predictions.

\begin{acknowledgments}
This work is supported by the National Natural Science Foundation of China
(Nos. 11875027, 12475121, 12405134),
the Fundamental Research Funds for the Central Universities (2026SL014),
and the High-Performance Computing Platform of North China Electric Power University.
X.H.W. acknowledges funding from the China Scholarship Council (File No. 202506650039).
\end{acknowledgments}


%

\end{document}